\documentclass[11pt,letterpaper]{article}
\usepackage[T1]{fontenc}
\usepackage{lmodern}
\usepackage[letterpaper,margin=1in,footskip=31pt]{geometry}
\usepackage{amsmath,amssymb,amsthm}
\usepackage{microtype}
\usepackage{booktabs,array,tikz}
\usepackage{enumitem}
\usepackage[font=small,labelfont=bf,labelsep=period]{caption}
\usepackage{xurl}
\usepackage{hyperref}
\definecolor{linkblue}{RGB}{20,64,111}
\hypersetup{
  pdftitle={Exact Multi-Robot Patrol Scheduling on Trees via a Linear-Time Feasibility Algorithm},
  pdfauthor={Li-Hsuan Chen, Wing-Kai Hon, Ling-Ju Hung, Hao-Tsung Yang},
  pdfsubject={Algorithms for multi-robot patrolling on trees},
  pdfkeywords={multi-robot patrolling, cyclic schedules, tree metrics, min-max latency},
  colorlinks=true,allcolors=linkblue,bookmarksnumbered=true
}
\newtheorem{theorem}{Theorem}
\newtheorem{lemma}[theorem]{Lemma}
\newtheorem{corollary}[theorem]{Corollary}
\setlist[enumerate]{topsep=.45em,itemsep=.35em,parsep=0pt}
\DeclareMathOperator{\prem}{prem}

\newcommand{\cT}{\mathcal T}
\newcommand{\cF}{\mathcal F}
\newcommand{\Rgeq}{\mathbb R_{\geq0}}
\newcommand{\Topt}{T^*}
\newcommand{\TFopt}{T_{\!F}^*}

\title{Exact Multi-Robot Patrol Scheduling on Trees\\
       via a Linear-Time Feasibility Algorithm}
\author{Li-Hsuan Chen\textsuperscript{1,*}\qquad
        Wing-Kai Hon\textsuperscript{2}\\[.3em]
        Ling-Ju Hung\textsuperscript{3}\qquad
        Hao-Tsung Yang\textsuperscript{4}}
\date{}

\makeatletter
\renewcommand{\@maketitle}{%
  \begin{center}
    {\LARGE\bfseries \@title\par}
    \vspace{1.15em}
    {\large\begin{tabular}{@{}c@{}}\@author\end{tabular}\par}
    \vspace{.8em}
    \small
    \textsuperscript{1}Department of Computer Science and Information Engineering,\\
    National Chung Cheng University, Chiayi 62102, Taiwan\\[.35em]
    \textsuperscript{2}Department of Computer Science, National Tsing Hua University, Hsinchu 300, Taiwan\\[.35em]
    \textsuperscript{3}Department of Creative Technologies and Product Design,\\
    National Taipei University of Business, Taipei 100, Taiwan\\[.35em]
    \textsuperscript{4}Department of Computer Science and Information Engineering,\\
    National Central University, Taoyuan 320, Taiwan\\[.75em]
    \textsuperscript{1,*}Corresponding author: \href{mailto:lhchen@ccu.edu.tw}{\texttt{lhchen@ccu.edu.tw}}\\[.2em]
    {\footnotesize
    \textsuperscript{2}\href{mailto:wkhon@cs.nthu.edu.tw}{\texttt{wkhon@cs.nthu.edu.tw}}\qquad
    \textsuperscript{3}\href{mailto:ljhung@ntub.edu.tw}{\texttt{ljhung@ntub.edu.tw}}\qquad
    \textsuperscript{4}\href{mailto:htyang@g.ncu.edu.tw}{\texttt{htyang@g.ncu.edu.tw}}}
  \end{center}%
}
\makeatother

\begin{document}
\maketitle

\begin{abstract}
We study min--max latency patrolling on a positively edge-weighted tree
with $n$ vertices, all monitored with equal priority. A team of $k$ robots
of speed at most one must minimize the longest time any vertex remains
unvisited over an infinite horizon. We prove that an optimal schedule
can always be obtained by deleting edges and assigning groups of equally
spaced robots to depth-first tours of the resulting components, with
stationary robots at singletons. This establishes cyclic optimality for
this class of tree metrics. The proof uses a sliding-window dilation
inequality for integer robot counts to derive a lower bound without
assuming fixed robot assignments. We then give a postorder algorithm
that computes the minimum robot count and a witnessing forest for any
positive latency target in $O(n)$ arithmetic operations. For total edge
length $W$, this yields a schedule within additive error $\varepsilon$
of optimum in $O(n\log(2+W/\varepsilon))$ arithmetic operations for real
lengths, and an exact optimal schedule in $O(n\log(2+Wk)+k)$ for
integral lengths.
\end{abstract}

\noindent\textbf{Keywords:} multi-robot patrolling, cyclic schedules, tree metrics, min--max latency.

\section{Introduction}\label{sec:introduction}

The multi-robot patrolling problem asks a team of robots to repeatedly visit a given set of sites. The latency of a site measures the longest time for which the site remains unvisited, and the objective is to minimize the maximum latency over all sites. This problem has various applications, including security patrol, surveillance, and persistent environmental monitoring~\cite{elmaliach2009area, pasqualetti2012, portugal2013distributed}.

\begin{table}[!t]
\caption{Selected results for equal-priority sites. Here $n$ is the
number of sites, and $W$ is the total tree length. In the first two rows, $\varepsilon>0$ is slack in the approximation ratio. In the last row, $\varepsilon$ bounds the additive latency error and time is measured in arithmetic operations.}
\label{tab:comparison}
\centering
\small
\renewcommand{\arraystretch}{1.16}
\setlength{\tabcolsep}{.019\linewidth}
\begin{tabular}{@{}>{\raggedright\arraybackslash}p{.24\linewidth}
                   >{\raggedright\arraybackslash}p{.48\linewidth}
                   >{\raggedright\arraybackslash}p{.20\linewidth}@{}}
\toprule
Setting & Guarantee & Source\\
\midrule
General metrics & $(3-3/k+\varepsilon)$ approximation in polynomial time for fixed $k\geq2$ and $\varepsilon>0$
  & \cite{afshani2022cyclic}\\
Euclidean sites & $(2-2/k+\varepsilon)$ approximation in polynomial time for fixed $k\geq2$, $\varepsilon>0$, and dimension
  & \cite{afshani2022cyclic}\\
Sorted sites on a line & Exact optimization in $O(n)$ time
  & \cite{afshani2021approximation,frederickson1991centers}\\
Stars, leaf sites & Exact optimization by $O(n\log n)$-time sorting
  & \cite{chen2025stars}\\
Tree roadmaps (finite horizon) & Exact forest optimization in $O((k-1)!n)$ time
  & \cite[Theorem VII.4]{pasqualetti2012}\\
\midrule
\textbf{Trees, all vertices monitored}
  & \textbf{Unrestricted patrols}: exact fixed-target robot count in $O(n)$ time;
    additive error $\varepsilon$ in $O(n\log(2+W/\varepsilon))$ time;
    exact with integral lengths in $O(n\log(2+Wk)+k)$ time
  & This work\\
\bottomrule
\end{tabular}
\end{table}

The authors of~\cite{afshani2021approximation} developed approximation algorithms for the weighted min-max latency problem in general metrics and an exact algorithm for the unweighted problem on a line. A \emph{cyclic schedule} partitions the sites into groups and assigns a separate team of robots to each group. The robots in a team move in the same direction at equal spacing along a shortest closed tour of their group's sites.
The same authors subsequently investigated cyclic schedules for the unweighted problem~\cite{afshani2022cyclic}, proving that the best cyclic schedule is a $2(1-1/k)$-approximation of the unrestricted optimum for $k\geq 2$ and obtaining a $(3-3/k+\varepsilon)$-approximation algorithm for general metrics in polynomial time for fixed $k\geq2$ and $\varepsilon>0$. They further established cyclic optimality for $k=2$ and conjectured that it holds for arbitrary $k$.

In this work, we study the multi-robot patrolling problem on trees with positive edge lengths, where every vertex is monitored with equal priority. We resolve the above conjecture for this class of tree metrics. In fact, we prove a stronger structural statement: every latency bound achievable by an unrestricted infinite schedule using at most $k$ robots can also be achieved by a forest-based schedule with the same robot budget. Such a schedule is obtained by deleting edges from the tree and assigning one or more robots to each resulting component. For a nontrivial component, the assigned robots are evenly spaced along a depth-first tour and move in the same direction at unit speed; robots assigned to a singleton remain there.

To prove the optimality of forest-based schedules, we first replace arbitrary schedules with periodic ones at the cost of arbitrarily small additional latency and then use a dilation inequality to establish lower bounds on the robot-time required by each subtree. This structural result allows us to develop a linear-time feasibility algorithm that determines the minimum number of robots required to achieve a given latency bound. Combined with binary search, this yields an additive-$\varepsilon$ approximation for arbitrary positive edge lengths and an exact optimization algorithm for integral edge lengths.

\paragraph*{Related work.}
Pasqualetti, Franchi, and Bullo~\cite{pasqualetti2012} studied optimal subtree collections in a finite-horizon refresh-time model and obtained an $O((k-1)!n)$ algorithm using the tree-tour machinery of~\cite{nagamochi2004}. In contrast, our proof establishes a direct infinite-horizon lower bound without relying on the finite-horizon characterization, and our feasibility algorithm avoids enumerating robot allocations. For sites on a line, the authors of~\cite{afshani2021approximation} showed that one robot per interval suffices for optimality, and the optimal interval partition can be computed in linear time on sorted sites using tree $k$-center~\cite{frederickson1991centers}. The authors of~\cite{chen2025stars} gave an exact algorithm for the leaf-monitored star case based on sorting. Hsu's thesis~\cite{hsu2024stars} also treats rooted stars. The authors of~\cite{collins2013fragmented} study a different choice of monitored set: selected segments of a curve rather than discrete sites.

For unequal site priorities, Alamdari, Fata, and Smith~\cite{alamdari2014monitoring} study the single-robot problem, and Chen, Hung, and Klasing~\cite{chen2024multiclass} use multiclass spanning forests to approximate multi-robot patrols. Asghar, Sundaram, and Smith~\cite{asghar2025recharging} study both latency and robot count when robots must periodically recharge.

Table~\ref{tab:comparison} summarizes the results for different models.
Our model requires every tree vertex to be monitored, so it excludes trees with unmonitored Steiner vertices.

\section{Model and Forest Demand}\label{sec:model}

Let $\cT=(V,E)$ be a nonempty tree with $n=|V|$ vertices, edge lengths
$\ell:E\to\mathbb R_{>0}$, and total length
$W=\sum_{e\in E}\ell(e)$.
Its geometric realization $|\cT|$ includes the interiors of
all edges. The distance $d(x,y)$ is the length of the unique
path from $x$ to $y$, including any partial edges.

All vertices are monitored with equal priority, while robots
may move continuously along the edges.
A schedule $X$ for $k$ robots consists of $k$ maps
$x_i:\Rgeq\to|\cT|$, where $x_i(t)$ denotes the position
of robot $i$ at time $t$.
We require $d(x_i(t),x_i(t'))\leq |t-t'|$ for all $i$
and $t,t'\geq 0$, i.e., each robot moves at speed at most 1.
Robots may wait, meet, or pass each other, and their initial
positions can be chosen freely.
The latency of a schedule $X$ is defined as
\[
 \mathcal L(X)=\max_{v\in V}\sup\{b-a:0\le a<b,\ 
 x_i(t)\ne v\text{ for all }i\text{ and }t\in(a,b)\}.
\]
The supremum of an empty set is taken to be zero.
Note that this definition also accounts for the time before
the first visit to each vertex.

\paragraph*{Problem definition.}
Given a tree $\cT$ with edge lengths $\ell$ and an integer
robot budget $k\geq 1$, our goal is to find an infinite patrol
schedule that minimizes the latency.
We denote the optimal latency by
$\Topt=\inf_X\mathcal L(X)$, where the infimum is taken
over all schedules using at most $k$ robots.
We seek a finite description of an optimal schedule,
or a schedule with latency at most $\Topt+\varepsilon$
for a given tolerance $\varepsilon>0$.
For optimization, it suffices to consider the case $1\leq k<n$,
since otherwise placing one stationary robot at each vertex gives
$\Topt=0$.

\paragraph*{Forest-based schedules.}
Although robots are free to move throughout the tree,
we will show that there always exists an optimal schedule
of the following form.
The tree is partitioned into a collection of components
by deleting edges, and each component is assigned one or
more robots.
The robots assigned to a nontrivial component are evenly
spaced along a depth-first tour and move in the same
direction at unit speed.

Formally, let $\cF$ be a forest obtained by deleting a
subset of edges from $\cT$, and let $w(C)$ denote the
total edge length of a component $C\in\cF$.
A \emph{forest certificate} $(\cF,m)$ assigns a positive
integer $m_C$ to each component $C$, such that
$\sum_C m_C\leq k$.
We define the cost $\Phi$ of a forest certificate and the
minimum forest cost $\TFopt$ as
\begin{equation}\label{eq:forest-cost}
 \Phi(\cF,m)=\max_{C\in\cF} 2w(C)/m_C,\qquad
 \TFopt=\min_{(\cF,m):\,\sum_Cm_C\leq k}\Phi(\cF,m).
\end{equation}

A depth-first tour of a nontrivial component $C$ traverses
each edge exactly twice and thus has length $2w(C)$.
With $m_C$ evenly spaced robots moving at unit speed
along the tour, each vertex receives its first visit within
$2w(C)/m_C$ time units,
and the gap between consecutive visits is at most
this value.
A leaf of $C$ is visited exactly once per tour and
therefore attains this latency bound.
This also holds for a leaf created by deleting an edge,
since every vertex of $\cT$ is monitored.
For a singleton component, each assigned robot
stays at its only vertex, giving zero latency.
Hence, every forest certificate yields a schedule with
latency $\Phi(\cF,m)$, and we have $\Topt\leq\TFopt$.
Moreover, $\TFopt$ is attained because there are only
finitely many forest certificates.

\paragraph*{Robot requirements for forest-based schedules.}
Given a latency bound $T>0$, we study the number of robots
required to patrol each subtree under forest-based schedules.
Let $B=T/2$. One robot can patrol a component $C$ at latency
at most $T$ if and only if $w(C)\leq B$.
The minimum number of robots required by a component of
total edge length $x\geq 0$ is
$q_B(x)=\max\{1,\lceil x/B\rceil\}$.

Note that $q_B(x)B-x$ is the unused patrol capacity of a
component of total length $x$ with this number of robots.
This capacity can be used to patrol additional edge length
when components are merged.

Root $\cT$ at an arbitrary vertex $r$, and let $\cT_v$
denote the subtree rooted at $v$.
For a forest of $\cT_v$, let $C_v$ be the component
containing $v$.
Only $C_v$ can extend beyond $\cT_v$ when subtrees are merged.
The integral demand counts $q_B(w(C))$ robots for each component $C$.
The fractional demand leaves only the contribution of $C_v$ unrounded:
\begin{align}
 K_v &= \min_{\cF}\sum_{C\in\cF}q_B(w(C)),
       \label{eq:forest-objective}\\
 D_v &= \min_{\cF}\left[
       \frac{w(C_v)}{B}+\sum_{C\in\cF,\ C\ne C_v}q_B(w(C))
       \right].
       \label{eq:fractional}
\end{align}
Both minima are taken over all forests obtained by
deleting edges from $\cT_v$. We keep the dependence of
$K_v$ and $D_v$ on the fixed target $T$ implicit.
The integral demand $K_v$ is the minimum number of
robots required by a forest-based schedule on $\cT_v$,
whereas the fractional demand $D_v$ preserves the unrounded
demand of the root component when it may later be merged.
In particular, for a leaf $v$, we have $K_v=1$ and $D_v=0$.

\begin{figure}[htbp]
    \centering
    \begin{tikzpicture}[font=\small,
                vertex/.style={circle,draw,fill=white,
                               minimum size=5mm,inner sep=1pt}]
            \node[vertex] (a) at (0,0) {$a$};
            \node[vertex] (v) at (1.6,0) {$v$};
            \node[vertex] (u) at (4.2,0) {$u$};
            \node[vertex] (b) at (6.0,0.55) {$b$};
            \node[vertex] (c) at (6.0,-0.55) {$c$};
            \draw[thick] (a)--node[above] {$4$} (v);
            \draw[thick,dashed] (v)--node[above] {$7$ (cut)} (u);
            \draw[thick] (u)--node[above] {$4$} (b);
            \draw[thick] (u)--node[below] {$5$} (c);
            \node at (0.8,-1.18) {$w(C_v)=4$};
            \node at (5.1,-1.18) {$w(C_u)=9$};
        \end{tikzpicture}
    \caption{Robot demand at $T=10$ ($B=5$). Patrolling the tree as one component requires
    $q_B(20)=4$ robots. Cutting $vu$ gives components of lengths
    $4$ and $9$, requiring $q_B(4)+q_B(9)=1+2=3$ robots.}
    \label{fig:robot-demand}
\end{figure}
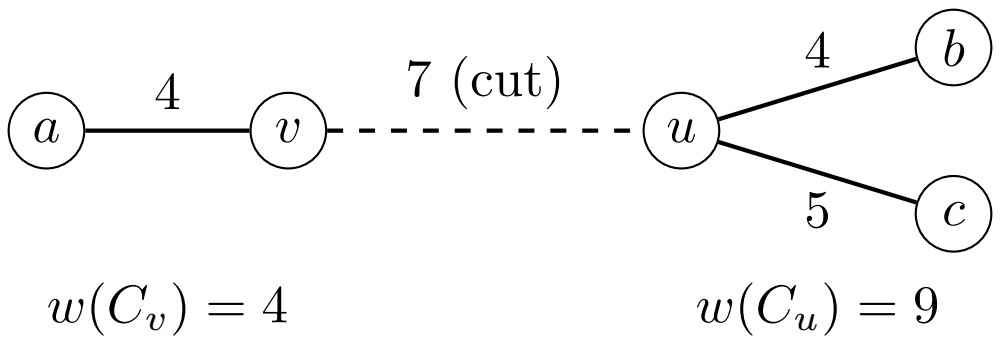

Figure~\ref{fig:robot-demand} illustrates how deleting an
edge can reduce the integral demand. At $T=10$, the cut shown gives
a forest that requires three robots. Two robots could serve at most
two components, since each requires at least one robot. Thus at most
one edge could be deleted, leaving at least $20-7=13$ units of edge
length, more than their combined capacity of $2B=10$. Hence $K_v=3$ when the tree is rooted at $v$.

Since the fractional demand relaxes the integral demand,
we have $D_v\leq K_v$.
Conversely, rounding the demand of $C_v$ in a forest
attaining $D_v$ increases the total demand by at most one,
including the case where $C_v$ is a singleton.
It follows that
\begin{equation}\label{eq:rounding}
 D_v\leq K_v\leq\lfloor D_v\rfloor+1.
\end{equation}

To express $D_v$ in terms of the demands of its children,
consider an edge $vu$, where $u$ is a child of $v$.
If $vu$ is deleted, the components in $\cT_u$ are separate
from $C_v$ and contribute $K_u$ to the demand.
If $vu$ is retained, the components containing $u$ and $v$
are merged, and the contribution is
$D_u+\ell(vu)/B$.
Since the demands of the merged root components are
fractional, their contributions are additive.
The choice for each child can therefore be made
independently, giving
\begin{equation}\label{eq:fractional-recurrence}
 D_v=\sum_{u\text{ child of }v}
 \min\{K_u,D_u+\ell(vu)/B\}.
\end{equation}

For comparison, let $K(T)$ denote the minimum number of
robots required by any infinite patrol schedule with latency
at most $T$, without any restriction on its structure.
Since forest-based schedules are a special case of such
schedules, we have $K(T)\leq K_r$.
In the next section, we use the demand quantities above
to prove the reverse inequality, establishing the optimality
of forest-based schedules.

\section{Optimality of Forest-Based Schedules}\label{sec:normal-form}
We show that restricting patrol schedules to forest-based schedules does not increase the optimal latency.

\begin{theorem}[Optimality of forest-based schedules]
\label{thm:forest-characterization}
For any integer $k\geq 1$ and any $T\geq 0$, if there
exists an infinite patrol schedule using at most $k$ robots
with latency at most $T$,
then there exists a forest certificate with the same robot
budget and cost at most $T$.
Consequently, $\Topt=\TFopt$, and $K(T)=K_r$ for every
$T>0$.
\end{theorem}

We first show how to simplify an arbitrary infinite schedule
in Subsection~\ref{subsec:periodic_schedule}, then establish
a robot-time lower bound in Subsection~\ref{subsec:dilation}.
We combine these results to prove
Theorem~\ref{thm:forest-characterization} in
Subsection~\ref{subsec:main-proof}.

\subsection{Periodic Schedules}
\label{subsec:periodic_schedule}
We first simplify the class of schedules under consideration.
We show that any feasible schedule can be replaced by a
periodic schedule with arbitrarily small additional latency
and two useful properties.
Note that the following lemma does not rely on the tree
structure and holds for general finite undirected graphs
with positive edge lengths.

\begin{lemma}[Existence of periodic schedules]
\label{lemma:opt_periodic}
If there exists an infinite patrol schedule with latency
strictly below $T$, then there exists a periodic schedule
with the same number of robots and latency strictly below
$T$. In addition, this schedule has the following two
properties:
\begin{enumerate}
    \item \textbf{Finite transitions.}
    Each robot makes finitely many transitions between
    vertices and edge interiors per period.

    \item \textbf{Positive occupation time.}
    Every vertex is occupied by at least one robot
    for a positive duration in every time window of length $T$.
\end{enumerate}
\end{lemma}

\begin{proof}
Let $X$ be an infinite schedule with latency at most $L<T$.

\emph{Proof idea.}
Imagine a clock at each vertex that records the time since
any robot last visited it. By compactness, we can find two
times $t_1<t_2$, more than $L$ apart, at which every robot
is arbitrarily close to its earlier position and every clock
is arbitrarily close to its earlier reading. We repeat the
patrol from $t_1$ to $t_2$, allowing a short time between
copies for the robots to return to their starting positions.
Why do we also match the clocks? When a new copy starts,
the wait until the next visit to a vertex is the same as
it was at $t_1$. The time already spent waiting can exceed
the clock reading at $t_1$ by at most the difference between
the two readings plus the return time. Thus the gap between
visits across the join can exceed $L$ by at most an arbitrarily
small amount. The slack $T-L$ leaves room for both the return
trip and the brief pauses introduced below.

We use $a_v(t)$ to denote the time elapsed since the most
recent visit to vertex $v$ as of time $t$.
After all vertices have been visited for the first time,
we have $0\leq a_v(t)\leq L$.
Now, consider the state of the schedule at time $t$,
consisting of the robot positions $x_i(t)$ and the values
$a_v(t)$ for all vertices.
Since the geometric realization of a finite graph is
compact and all values $a_v(t)$ lie in $[0,L]$, these
states lie in a compact space.

By sampling the states after all first visits at times
spaced more than $L$ apart and using compactness, we obtain
that for any $\delta>0$,
there exist two times $t_1<t_2$, with $t_2-t_1>L$, such that
\[
 d(x_i(t_1),x_i(t_2))<\delta
 \quad\text{for all }i,
\]
and
\[
 |a_v(t_1)-a_v(t_2)|<\delta
 \quad\text{for all }v\in V.
\]

We construct a periodic schedule by repeating the original
schedule between $t_1$ and $t_2$ and inserting an interval
of $\delta$ time units after each copy, during which each
robot returns from $x_i(t_2)$ to $x_i(t_1)$.
This is possible because these two positions are at distance
less than $\delta$ and each robot can travel along a shortest
path at unit speed and then wait if necessary.

Since $t_2-t_1>L$, every vertex is visited during the
repeated segment.
Let $b_v(t_1)$ be the time from $t_1$ to the next visit
to $v$, taking it to be zero if $v$ is occupied at $t_1$.
The gap between visits across two consecutive periods
is at most
\[
 a_v(t_2)+\delta+b_v(t_1)
 \leq a_v(t_1)+b_v(t_1)+2\delta
 \leq L+2\delta.
\]
By choosing $\delta$ sufficiently small, the resulting
periodic schedule has latency strictly below $T$.

We now show how to ensure the two additional properties.

\emph{Finite transitions.}
We simplify the trajectory of each robot without removing
any vertex visits. We treat each trajectory cyclically across the period boundary.
Consider two consecutive visits to distinct vertices $u$
and $v$.
We replace the motion between the last departure from $u$
and the first arrival at $v$ by waiting at $u$ followed
by a traversal of the same edge from $u$ to $v$ at unit speed, keeping the
original arrival time at $v$.
Excursions that return to the same vertex without visiting
another vertex are replaced by waiting.
A robot that visits only one vertex can stay there throughout the period; a robot that visits none can stay at any vertex.

Since every edge has positive length and the period is
finite, the resulting schedule has only finitely many
edge traversals per period.

\emph{Positive occupation time.}
At each vertex arrival time, we insert a short pause
during which all robots remain stationary.
Since every vertex is visited in each period, the gap
between consecutive visits increases by at most the total
duration of the pauses in one period.
As there are finitely many arrivals per period, we can
choose the pauses to be sufficiently short to keep the
latency strictly below $T$.

Every vertex visit now belongs to an interval of positive
occupation time.
Since the latency is strictly below $T$, every time window
of length $T$ contains a visit to each vertex in its interior.
Consequently, every vertex has positive occupation time
in every such window.
\end{proof}

\subsection{Dilation Inequality}
\label{subsec:dilation}
Suppose a schedule with latency strictly below $T$ exists.
By Lemma~\ref{lemma:opt_periodic}, we may assume that it is
periodic, with finite transitions and positive occupation
time. We extend this schedule periodically to all real times.

In this subsection, we analyze the additional travel costs
incurred by sharing robots between different subtrees.
In particular, we bound these costs even when robots
enter and leave subtrees at different times and their
movements cross time window boundaries.

Let $f_v(t)$ be the number of robots in the subtree
$\cT_v$ at time $t$, i.e.,
\[
 f_v(t)=\#\{i:x_i(t)\in|\cT_v|\}.
\]
Since each robot makes finitely many transitions per period,
$f_v(t)$ is an integer-valued periodic step function with
finitely many jumps\footnote{A jump is a change in the robot
count caused by robots entering or leaving the subtree.}
per period.

For a time window $[a,a+T]$, the integral
\[
 \int_a^{a+T} f_v(t)\,dt
\]
gives the total time spent by all robots in $\cT_v$ during
this window, which we call the \emph{robot-time}.
Let
\[
 I_v=\min_a\int_a^{a+T}f_v(t)\,dt
\]
be the minimum robot-time of $\cT_v$ over all time windows
of length $T$.
Since the schedule is periodic and the integral is continuous
in $a$, this minimum is attained.

Consider a vertex $v$ and its child $u$.
Let $g_{vu}(t)$ be the number of robots in the branch
consisting of $|\cT_u|$ and the interior of edge $vu$,
excluding $v$.
If a robot is in $\cT_u$ at time $\tau$, then it must
remain in this branch at any time $t$ satisfying
$|t-\tau|<\ell(vu)$, since reaching $v$ requires
traversing the edge $vu$.
Thus, for every such $\tau$, we have
$g_{vu}(t)\geq f_u(\tau)$.
Taking the essential supremum over these times gives
\[
 g_{vu}(t)\geq
 \operatorname*{ess\,sup}_{|\tau-t|<\ell(vu)}f_u(\tau).
\]

The following lemma allows us to derive a lower bound
on the robot-time of the entire branch from that of
$\cT_u$.

\begin{lemma}[Dilation of integer counts]
\label{lem:dilation}
Let $T>0$ and let $f(t)$ be a nonnegative integer-valued
periodic step function with finitely many jumps per period.
Let
\[
 A=\min_a\int_a^{a+T}f(t)\,dt.
\]
For $s>0$, define the dilated function
\[
 f_s(t)=\operatorname*{ess\,sup}_{|\tau-t|<s}f(\tau),
\]
where values at isolated time points are ignored.
Then
\begin{equation}\label{eq:dilation}
 \min_a\int_a^{a+T}f_s(t)\,dt
 \geq
 \min\left\{
 T\left\lceil\frac{A}{T}\right\rceil,A+2s
 \right\}.
\end{equation}
\end{lemma}

\begin{proof}
Let
\[
 A(s)=\min_a\int_a^{a+T}f_s(t)\,dt,
\]
with $A(0)=A$.
We study how $A(s)$ changes as $s$ increases.

For each positive integer $j$, the intervals on which
$f_s(t)\geq j$ are obtained, up to endpoint values, by
extending the corresponding intervals of $f(t)$ by $s$
in both directions.
As $s$ increases, upward jumps move to the left at unit
speed, while downward jumps move to the right at unit speed.
When jumps collide, the intervals may merge.
Since there are finitely many jumps per period, there are
only finitely many such events on any bounded range of $s$.
Each length-$T$ window meets a uniformly bounded number of superlevel interval endpoints per level. Moving these endpoints by at most $|\Delta s|$ changes the window integral by $O(|\Delta s|)$, uniformly in its starting time.
Moreover, dilation never decreases $f_s$ almost everywhere.
Thus, $A(s)$ is continuous and nondecreasing.

For a fixed $s$, moving a time window of length $T$ changes
its integral linearly whenever neither endpoint crosses
a jump.
We can therefore choose a minimizing window with at least
one endpoint at a jump whenever $f_s$ is not constant.
There are finitely many such candidate windows per period.
Between jump collisions and changes in the jumps inside a
candidate window, its integral is affine in $s$.
Taking the minimum over these candidates shows that $A(s)$
is piecewise affine.

Consider an open interval of $s$ on which $f_s$ is not
constant, the minimizing candidate is fixed, and the jumps
inside its window do not change.
Because one endpoint follows a jump and the window has
fixed length, both endpoints move with the same velocity
$\sigma\in\{-1,+1\}$. If both endpoints lie at jumps, the
two jumps have this same velocity.
Let $L$ and $R$ be the values of $f_s$ just inside the left
and right endpoints, respectively.
Let $U$ and $D$ be the total heights of the upward and
downward jumps strictly inside the window, respectively.
We have
\[
 R-L=U-D.
\]

As $s$ increases, the movements of the interior jumps
contribute $U+D$ to the derivative of $A(s)$.
The movement of the window contributes $\sigma(R-L)$.
Hence,
\[
 A'(s)=U+D+\sigma(R-L)
 =
 \begin{cases}
  2U, & \sigma=+1,\\
  2D, & \sigma=-1.
 \end{cases}
\]

Suppose that $A(s)$ is not an integer multiple of $T$.
Then $f_s$ cannot be constant inside the minimizing window.

If $\sigma=+1$ and $U=0$, we must have $R<L$.
Moreover, if there is a jump at the right endpoint, it
must be a downward jump, since it moves to the right
with the window.
Shifting the window slightly to the right would therefore
decrease its integral, contradicting its minimality.

Similarly, if $\sigma=-1$ and $D=0$, we must have $R>L$.
Moreover, if there is a jump at the left endpoint, it
must be an upward jump, since it moves to the left
with the window.
Shifting the window slightly to the left would therefore
decrease its integral, again contradicting its minimality.

Thus, since $U$ and $D$ are integers, we have $A'(s)\geq 2$
whenever $A(s)$ is not an integer multiple of $T$, except
at the finitely many breakpoints in any bounded range of $s$.
Starting from $A(0)=A$, this gives
\[
 A(s)\geq
 \min\left\{
 T\left\lceil\frac{A}{T}\right\rceil,A+2s
 \right\},
\]
where we use the monotonicity of $A(s)$ after it reaches
the next integer multiple of $T$.
If $A$ is already an integer multiple of $T$, the inequality
follows directly from monotonicity.
\end{proof}

Applying Lemma~\ref{lem:dilation} to $f_u(t)$ with
$s=\ell(vu)$ and using the pointwise bound $g_{vu}(t)\geq(f_u)_s(t)$ above, we obtain
\begin{equation}\label{eq:branch-lower-bound}
 \min_a\int_a^{a+T}g_{vu}(t)\,dt
 \geq
 \min\left\{
 T\left\lceil\frac{I_u}{T}\right\rceil,
 I_u+2\ell(vu)
 \right\}.
\end{equation}

\subsection{Proof of the Main Theorem}
\label{subsec:main-proof}
We now use the dilation inequality and the demand quantities
introduced in Section~\ref{sec:model} to show that any
feasible schedule requires at least as many robots as an
optimal forest-based schedule.

\begin{proof}[Proof of Theorem~\ref{thm:forest-characterization}]
We first consider a schedule with latency strictly below
$T$ using at most $k$ robots.
By Lemma~\ref{lemma:opt_periodic}, we may assume that the
schedule is periodic and satisfies the two additional
properties. We use the robot counts and robot-time quantities
defined in Subsection~\ref{subsec:dilation}.
We prove by induction that
\[
 I_v>TD_v
\]
for every vertex $v$.

If $v$ is a leaf, then $D_v=0$.
Since $v$ is occupied for a positive duration in every
time window of length $T$ and the minimum defining $I_v$
is attained, we have $I_v>0=TD_v$.

Now consider an internal vertex $v$ and assume that
$I_u>TD_u$ holds for every child $u$ of $v$.
By the induction hypothesis and \eqref{eq:rounding},
we have
\[
 \left\lceil\frac{I_u}{T}\right\rceil
 \geq \lfloor D_u\rfloor+1
 \geq K_u.
\]
Together with \eqref{eq:branch-lower-bound}, this implies
that for every time window $J$ of length $T$,
\begin{align*}
 \int_J g_{vu}(t)\,dt
 &\geq \min\left\{
 T\left\lceil\frac{I_u}{T}\right\rceil,
 I_u+2\ell(vu)
 \right\}\\
 &\geq \min\{TK_u,TD_u+2\ell(vu)\}\\
 &=T\min\{K_u,D_u+\ell(vu)/B\}.
\end{align*}

Let $J$ be a time window attaining $I_v$.
The child branches of $v$ are disjoint and together
cover $\cT_v$ except for vertex $v$ itself.
Since $v$ is occupied for a positive duration during $J$,
we obtain
\begin{align*}
 I_v
 &>\sum_{u\text{ child of }v}\int_J g_{vu}(t)\,dt\\
 &\geq T\sum_{u\text{ child of }v}
 \min\{K_u,D_u+\ell(vu)/B\}\\
 &=TD_v,
\end{align*}
where the last equality follows from
\eqref{eq:fractional-recurrence}.
This completes the induction.

At the root $r$, since the schedule uses at most $k$
robots, we have
\[
 kT\geq I_r>TD_r.
\]
As $k$ is an integer, \eqref{eq:rounding} gives
\[
 k\geq\lfloor D_r\rfloor+1\geq K_r.
\]
By the definition of $K_r$, there exists a forest-based
schedule using at most $k$ robots with latency at most $T$.

It remains to consider schedules with latency at most $T$,
rather than strictly below $T$.
For every $\varepsilon>0$, we apply the above argument
with latency target $T+\varepsilon$.
This gives a forest certificate with cost at most
$T+\varepsilon$ and robot budget $k$.
Since there are only finitely many forest certificates
with this budget, at least one of them occurs infinitely
often along a sequence of $\varepsilon$ tending to zero.
Its cost is therefore at most $T$.

Applying this result to schedules with latency approaching
$\Topt$ gives $\TFopt\leq\Topt$.
Together with $\Topt\leq\TFopt$, established in
Section~\ref{sec:model}, we obtain $\Topt=\TFopt$.
Since the minimum forest cost is attained, there always
exists an optimal forest-based schedule.

For $T>0$, applying the first part of the theorem to a schedule
using $K(T)$ robots gives $K_r\leq K(T)$. The reverse inequality
follows from Section~\ref{sec:model}, so $K(T)=K_r$.
\end{proof}

\paragraph*{Consequence for cyclic optimality.}
Consider the metric model of~\cite{afshani2022cyclic},
where the sites form a complete graph equipped with
tree distances.
Any patrol schedule in this model can be mapped to a
schedule on the tree by replacing each metric edge with
its corresponding tree path of the same length.
This preserves the speed constraint and does not remove
any vertex visits.

Conversely, for each forest component $C$, a shortest
metric tour of its vertices has length $2w(C)$.
The upper bound follows by shortcutting a depth-first tour
of $C$.
The lower bound follows from the fact that every retained
edge separates two sets of vertices and must be crossed
at least twice in any closed tour visiting all vertices
of $C$.

Thus, by placing the assigned robots evenly along these
metric tours, we obtain a cyclic schedule with the same
latency as the corresponding forest-based schedule.
Any unused robots can be assigned to a component, with
the robots evenly spaced again if it is nontrivial, without
increasing the latency.
By Theorem~\ref{thm:forest-characterization}, this proves
that an optimal cyclic schedule exists for tree metrics
in which every tree vertex is a monitored site.

Since $K(T)=K_r$ by Theorem~\ref{thm:forest-characterization},
a latency bound $T>0$ is feasible with a budget of $k$ robots
if and only if $K_r\leq k$. In the next section, we show how
to compute $K_r$ in linear time.

\section{Linear-Time Feasibility}\label{sec:feasibility}
By Theorem~\ref{thm:forest-characterization}, the minimum
number of robots required to achieve a given latency bound
$T>0$ is $K_r$.
In this section, we show how to compute $K_r$ and its
corresponding forest in linear time.

For $x\geq0$, define the positive remainder
\[
 \prem_B(x)=
 \begin{cases}
 0,&x=0,\\
 x-(\lceil x/B\rceil-1)B,&x>0.
 \end{cases}
 \qquad
 x=(q_B(x)-1)B+\prem_B(x).
\]
In particular, $\prem_B(jB)=B$ for positive integers $j$, whereas a
singleton has remainder zero. For each subtree, use the state
$(K_v,L_v)$ where $L_v$ is the minimum root remainder among forests
of demand $K_v$. The fractional charge of \emph{any} forest with
integer demand $K$ and root remainder $L$ is $K-1+L/B$.
Since $0\leq L\leq B$, a lexicographically smallest $(K,L)$ also
minimizes fractional charge. In particular $D_v=K_v-1+L_v/B$.

For each child $c$ let $a_c=\ell(vc)+L_c$, and set
$M_v=\{c:a_c\leq B\}$ and $S_v=\sum_{c\in M_v}a_c$.
Retain precisely the edges to children in $M_v$. Then
\begin{align}
 K_v&=\sum_{c\notin M_v}K_c+\sum_{c\in M_v}(K_c-1)+q_B(S_v),
       \label{eq:K-recurrence}\\
 L_v&=\prem_B(S_v).\label{eq:L-recurrence}
\end{align}
For a leaf this gives $(1,0)$. If $M_v$ is empty, the term
$q_B(0)=1$ pays for the monitored singleton $v$.

\paragraph*{Implementation.}
Process the tree in postorder and mark each edge cut or retained by the
test $a_c\leq B$. Accumulate the first two sums of
\eqref{eq:K-recurrence} in $A$ and the effective lengths $a_c$ of the retained children in $S_v$.
To normalize $S_v$, start with $(p,R)=(1,S_v)$ and, while $R>B$,
subtract $B$ from $R$ and increment $p$. Store $(K_v,L_v)=(A+p,R)$.
The output is $K_r$ and the forest of retained edges.

\begin{theorem}[Correctness of the recurrence]\label{thm:dp-correct}
Equations~\eqref{eq:K-recurrence}--\eqref{eq:L-recurrence} compute the
lexicographically minimum state at every vertex. At the root, the
algorithm gives the minimum number of robots for an unrestricted
infinite schedule of latency at most $T$.
\end{theorem}
\begin{proof}
The leaf case is immediate. Inductively each child state attains both
$K_c$ and $D_c$. The fractional cost of merging, less the cost of cutting,
is $D_c+\ell(vc)/B-K_c=(a_c-B)/B$. Thus the stated cut/merge rule attains
$D_v$ by~\eqref{eq:fractional-recurrence}.

If at least one edge merges, the root component has positive length,
so rounding its demand gives a total of $\lceil D_v\rceil$ robots,
a lower bound on the demand of any forest. This explains merging at
equality: it can avoid a singleton without increasing fractional cost.
If no edge merges, every merge would strictly increase fractional cost,
so all forests attaining $D_v$ have a singleton root and integer
demand $D_v+1$. Here $D_v$ is an integer, and any forest with fractional
cost greater than $D_v$ also has integer demand at least $D_v+1$.
In both cases the constructed forest has minimum integer demand.
For that demand, minimizing $D_v$ minimizes the residual, since the
fractional cost is $K_v-1+L_v/B$.

For each merged child $c$, if its root component needs $p_c$ robots,
its length is $(p_c-1)B+L_c$. The merged root length at $v$ is
$\sum_{c\in M_v}(p_c-1)B+S_v$. If $M_v\ne\varnothing$, the full
$B$-units in that sum cancel against the removed child-component
demands, leaving the contribution $q_B(S_v)$ and residual
$\prem_B(S_v)$. The formulas also hold when $M_v=\varnothing$.
Theorem~\ref{thm:forest-characterization} identifies $K_r$ with
the unrestricted robot count.
\end{proof}

\begin{corollary}[Decision complexity]\label{cor:decision-complexity}
For positive real lengths and $T>0$, the minimum robot count and a
witnessing forest can be computed in $O(n)$ arithmetic operations
and $O(n)$ space, without a unit-cost ceiling or floor primitive.
\end{corollary}
\begin{proof}
Each merge adds at most $B$ to $S_v$, so $0\leq S_v\leq d_v B$
for $d_v$ children. Starting at $p=1$, the subtraction loop returns
$(q_B(S_v),\prem_B(S_v))$ in at most $\max(0,d_v-1)$ iterations.
The scans and loops sum to $O(n)$ operations. Storing the states and
edge marks uses $O(n)$ space. Without reconstruction data, streaming
completed children uses $O(h+1)$ auxiliary state space for tree height $h$.
The feasibility pass uses only additions, subtractions, comparisons,
and the initial division by two.
\end{proof}

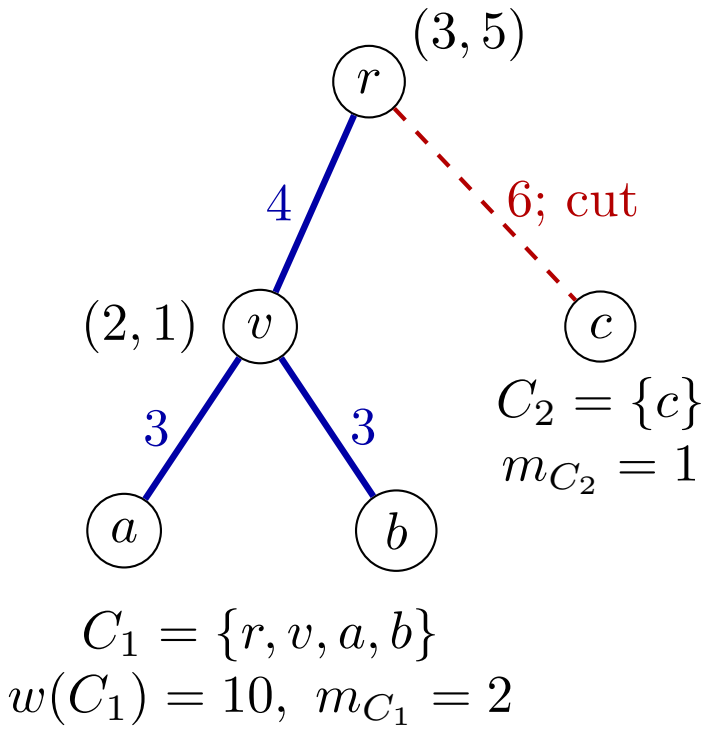
\begin{figure}[htbp]
\centering
\begin{tikzpicture}[scale=.9, every node/.style={font=\small},
 site/.style={circle,draw,fill=white,inner sep=2.5pt}]
\node[site] (r) at (0,1.9) {$r$};
\node[site] (v) at (-.8,.1) {$v$};
\node[site] (c) at (1.7,.1) {$c$};
\node[site] (a) at (-1.8,-1.4) {$a$};
\node[site] (b) at (.2,-1.4) {$b$};
\draw[very thick,blue!65!black] (r)--node[left] {$4$} (v);
\draw[very thick,blue!65!black] (v)--node[left] {$3$} (a);
\draw[very thick,blue!65!black] (v)--node[right] {$3$} (b);
\draw[thick,dashed,red!70!black] (r)--node[right] {$6$; cut} (c);
\node[anchor=south west] at (.15,1.9) {$(3,5)$};
\node[anchor=east] at (-1.1,.1) {$(2,1)$};
\node[align=center] at (-.8,-2.40) {$C_1=\{r,v,a,b\}$\\$w(C_1)=10,\ m_{C_1}=2$};
\node[align=center] at (1.7,-.7) {$C_2=\{c\}$\\$m_{C_2}=1$};
\end{tikzpicture}
\caption{Feasibility at $T=10$. Edge labels give lengths, the dashed edge is cut,
and the pairs at $r,v$ give the states $(K_v,L_v)$ at those vertices.}
\label{fig:example}
\end{figure}

\paragraph*{Example.}
In Fig.~\ref{fig:example}, take $T=10$ and $B=5$. The two leaf edges
at $v$ contribute $3+3=6$, giving $(K_v,L_v)=(2,1)$.
At $r$ the effective length from $v$ is $4+1=5$, so $rv$ merges at
equality, while the edge to $c$ has length $6$ and is cut.
Thus $(K_r,L_r)=(3,5)$: two robots tour a component of length $10$
and the third stays at $c$.

\section{Reconstruction and Optimization}\label{sec:optimization}
We first show how to construct a patrol schedule from
the forest returned by the feasibility algorithm.
We then use this algorithm to minimize the latency for
a given robot budget, obtaining an additive-$\varepsilon$
approximation for positive real edge lengths and an exact
solution for integral edge lengths.

\paragraph*{Reconstruction.}\label{sec:reconstruction}
For each component $C$ of the returned forest, sum its edge lengths and assign
$m_C=q_B(w(C))$. For a nontrivial component, put robots at equal
offsets on a depth-first tour. Unit speed suffices; to synchronize the component tours, move the robots in one direction at speed
$2w(C)/(m_CT)\leq1$. Each vertex receives a first visit within $T$, and successive visits are at most $T$ apart. A singleton receives a stationary robot.
Each moving group has period $m_CT$, and stationary robots admit any period. Thus there is a common period,
but the representation stores the tours, offsets, and speeds without
expanding that period. Traverse each tour once to place its ordered
offsets. Computing all allocations by subtraction takes at most
$\sum_C(m_C-1)\leq K_r\leq n$ iterations, so reconstruction costs
$O(n+k)$ time including the robot positions.

\begin{corollary}[Additive optimization for real lengths]\label{cor:approx}
For arbitrary positive real edge lengths and $\varepsilon>0$, a schedule
of latency at most $\Topt+\varepsilon$ can be computed in
$O(n\log(2+W/\varepsilon))$ arithmetic operations.
\end{corollary}
\begin{proof}
Feasibility is monotone in $T$, and a common tour gives $\Topt\leq2W/k$.
For $k<n$, maintain an infeasible lower endpoint (initially zero) and a
feasible upper endpoint (initially $2W/k$). Binary search using
Corollary~\ref{cor:decision-complexity} reduces the width to
$\varepsilon$ in $O(\log(2+W/\varepsilon))$ calls. Reconstruction
at the upper endpoint gives the stated guarantee.
\end{proof}

\begin{theorem}[Exact optimization for integral lengths]\label{thm:exact}
For positive integral edge lengths, the unrestricted optimum $\Topt$
and an optimal infinite schedule can be computed in
$O(n\log(2+Wk)+k)$ arithmetic operations.
\end{theorem}
\begin{proof}
For $k<n$ an optimal forest has a tight positive-length component,
so $\Topt=2s/m$ for integers $1\leq s\leq W$ and $1\leq m\leq k$.
Distinct fractions of this form differ by at least $2/k^2$ because
$|2s/m-2s'/m'|=2|sm'-s'm|/(mm')$. Binary search on $[0,2W/k]$
isolates $\Topt$ in an infeasible--feasible interval $(\lambda,u]$
of width less than $2/k^2$ in $O(\log(2+Wk))$ calls.

For each $m=1,\ldots,k$, test $s_m=\lfloor m\lambda/2\rfloor+1$
for $s_m\leq W$ and $2s_m/m\leq u$. This finds the unique distinct
candidate value in the interval: the width excludes two values,
and the tight component supplies one. To avoid unit-cost floors,
generate the powers of two up to $W$ by doubling. Starting from zero, add them in descending order whenever the sum would remain at most $\lambda/2$. This computes $\lfloor\lambda/2\rfloor$ in $O(\log(2+W))$ additions and comparisons. Maintain the integer and fractional parts
of $m\lambda/2$ by adding those of $\lambda/2$ and carrying one
when necessary, in $O(k)$ operations. Run the oracle and reconstruct
at the recovered optimum.
\end{proof}

The exact bound is weakly polynomial. Bisection endpoints use
$O(\log(2+Wk))$ bits, and exact rational arithmetic gives polynomial
bit complexity in the input size. Rational lengths can be scaled to
integers by the product of their denominators, whose bit length is at
most the sum of the denominators' encoding lengths.

\paragraph*{Funding.}
The National Science and Technology Council of Taiwan supported
Li-Hsuan Chen (grant \mbox{NSTC~113-2222-E-194-006-MY3})
and Ling-Ju Hung (grant \mbox{NSTC~115-2221-E-141-001-MY3}).

\clearpage
\begingroup
\small
\setlength{\parskip}{0pt}

\endgroup

\begin{samepage}
\section*{AI Statement}
OpenAI ChatGPT helped develop and draft the sliding-window dilation argument
and its use in the forest normal-form proof, and assisted with proof checks,
editing, and formatting. The authors are responsible for the proofs and all
submitted content.\par
\end{samepage}

\end{document}